\documentclass[11pt]{article}
\usepackage[letterpaper,margin=1in]{geometry}
\usepackage{amsmath,amssymb,graphicx,booktabs,longtable,array,hyperref}
\usepackage[numbers,sort&compress]{natbib}
\usepackage{float}
\hypersetup{hidelinks,pdfauthor={Toshiyuki Shimono},pdftitle={Relativistic aberration by two-focus projection on a stationary spheroidal screen}}
\newcommand{\uu}{\mathbf{u}}
\newcommand{\ex}{\hat{\mathbf{x}}}
\newcommand{\dd}{\mathrm{d}}
\title{Relativistic aberration by two-focus projection on a stationary spheroidal screen}\author{Toshiyuki Shimono\thanks{Research Organization of Information and Systems (ROIS), Tokyo, Japan. E-mail: \href{mailto:shimono@ism.ac.jp}{shimono@ism.ac.jp}}\hspace{0.45em}\textsuperscript{,}\hspace{0.16em}\thanks{Generative AI tools assisted with manuscript drafting, algebraic checks, and figure preparation.}\hspace{0.45em}}\date{1 December 2026}
\begin{document}\maketitle\begin{abstract}
Consider a stationary planetarium with a prolate spheroidal screen, a panoramic projector at one focus, and an observer at the other. The projector displays the scene received by an observer at rest at a chosen spacetime event, using the original viewing directions. The view from the other focus reproduces exactly the directions and apparent shapes seen by an observer moving along the major axis in the direction from the observer to the projector at that same event. With the appropriate reference image, this holds regardless of source distance or motion, including the angular appearance associated with the Penrose--Terrell effect. The simulated speed is $v=\beta c$, where $\beta=2e/(1+e^2)$, $e$ is the eccentricity, and $c$ is the speed of light in vacuum. For a given speed, the screen is less elongated than in Hamilton's one-focus stretched-sphere construction. Let $r_1$ and $r_2$ be the distances from a screen point to the projector and observer, respectively. The relativistic frequency ratio is simply $\nu'/\nu=r_2/r_1$, so redshifts and blueshifts can be read directly from the geometry. Reproducing the corresponding changes in color and radiance requires separate control of the projected light. The solid-angle Jacobian is $(r_1/r_2)^2$. We give two proofs of the angular equivalence, using focal distances and the composition of two equal collinear boosts. Conversely, for two fixed distinct points assigned to the projector and observer and a prescribed nonzero boost directed from the observer to the projector, the corresponding spheroid is the unique continuous full-sky radial screen realizing the aberration map, with each ray from either point intersecting the screen exactly once.
\end{abstract}
\section{Introduction}

Relativistic aberration changes the apparent directions of sources on the sky. At high speed, much of the sky is compressed into a small angular region ahead of the observer. Computer simulations and planetarium presentations make this striking consequence of special relativity accessible to students~\cite{kraus,sherin,planetarium}. We consider a complementary approach: can the geometry of a stationary screen itself implement the angular transformation, without a digital angular remapping?

The classic studies of Penrose and Terrell showed that the photographed appearance of a relativistically moving body must not be identified with its Lorentz-contracted shape~\cite{penrose,terrell}. Terrell also discusses the conformal direction map on the celestial sphere. Our construction implements that direction map at a specified observation event, using a reference image that incorporates the corresponding retarded emission events.

Place an ideal panoramic projector at one focus of a prolate spheroid and an observer at the other. Label every outgoing direction of the projector by the corresponding direction of a reference sky. Every point of the screen is then associated with two viewing directions. We show that this correspondence is exactly the aberration map of a boost along the major axis. The reference image is the angular scene received by an observer at rest in the reference frame at the same spacetime event as the simulated observer. No assumption of distant or stationary sources is needed for the direction map; the distinction between a single image and a sequence of observations is discussed in Sec.~\ref{sec:scope}.

The underlying focal geometry is established mathematics. Frantz and Wilker investigated focusing properties of ellipses and ellipsoids~\cite{frantz,wilker}; the appendix of Plakhov, Tabachnikov, and Treschev and the exposition by Levi explicitly connect the two-focus map of an ellipse with fractional-linear transformations~\cite{plakhov,levi}. Hamilton uses a stretched celestial sphere viewed from a focus to implement relativistic perspective~\cite{hamilton}, and Michel relates ellipsoidal wavefronts to aberration and Doppler shifts~\cite{michel}. Building on these results, we develop a stationary two-focus projection model of relativistic aberration. We give two proofs, establish a converse, compare screen shapes, and express the Doppler factor and solid-angle Jacobian directly in terms of focal distances.

\section{Aberration of light}

Let $S'$ move with speed $v=\beta c$ along the positive $x$ axis relative to an inertial frame $S$, where $c$ is the speed of light in vacuum, $0\leq\beta<1$, and $\gamma=(1-\beta^2)^{-1/2}$. Directions point \emph{toward} sources, opposite to photon propagation. Write $\uu=\mu\ex+\uu_\perp$, where $\mu=\cos\theta$ and $\phi$ is the azimuth about the $x$ axis. At the observation event, a photon has four-momentum $p^\alpha=(E/c,-E\uu/c)$ in $S$, with component index $\alpha=0,1,2,3$. Here $E$ is its energy, and the minus sign reflects the direction of photon propagation. Write $p_x=-E\mu/c$ and $\mathbf p_\perp=-E\uu_\perp/c$ for the spatial momentum components. The Lorentz boost along $+x$ gives
\[
\begin{aligned}
E'&=\gamma(E-vp_x)=\gamma E(1+\beta\mu),\\
p'_x&=\gamma(p_x-vE/c^2)=-\gamma E(\mu+\beta)/c,\\
\mathbf p'_\perp&=\mathbf p_\perp=-E\uu_\perp/c.
\end{aligned}
\]
By Planck's relation, photon energy is proportional to frequency. Thus the frequency ratio is

\begin{equation}\label{eq:D}D=\frac{E'}{E}=\frac{\nu'}{\nu}=\gamma(1+\beta\mu).\end{equation}

To obtain the new viewing direction, use $\mu'=\cos\theta'=-cp'_x/E'$ and $\uu'_\perp=-c\mathbf p'_\perp/E'$. Substitution of the transformed momentum and Eq.~(\ref{eq:D}) gives
\[
\mu'=\frac{\gamma E(\mu+\beta)}{\gamma E(1+\beta\mu)},\qquad
\uu'_\perp=\frac{E}{E'}\uu_\perp.
\]
Hence the aberration map $\mathcal A_\beta$ on the unit sphere is

\begin{equation}\label{eq:ab}\boxed{\mu'=\frac{\mu+\beta}{1+\beta\mu},\qquad \uu'_\perp=\frac{\uu_\perp}{D}.}\end{equation}

The azimuth is unchanged, except for its coordinate ambiguity at the poles. For $\beta>0$, every nonaxial direction moves toward the forward pole, and the two poles are fixed. In particular, a transverse direction is seen at $\theta'=\arccos\beta$.

\section{Two-focus geometry}

Let the screen be the prolate spheroid

\begin{equation}\label{eq:surface}\mathcal E=\left\{(x,y,z):\frac{x^2}{a^2}+\frac{y^2+z^2}{b^2}=1\right\},\quad a\ge b>0,\quad e=\sqrt{1-b^2/a^2}.\end{equation}

The two foci are $F_1=ae\ex$ and $F_2=-ae\ex$, occupied by the projector and observer, respectively. The eccentricity $e$ is the ratio of the distance between the two foci to the length of the major axis, $e=|F_1-F_2|/(2a)$. For a point $P\in\mathcal E$, define the two distances and viewing directions by

\begin{equation}\label{eq:dir}r_i=|P-F_i|,\qquad \uu=\frac{P-F_1}{r_1},\qquad \uu'=\frac{P-F_2}{r_2}.\end{equation}

\begin{figure}[!htbp]\centering\includegraphics[width=.72\linewidth]{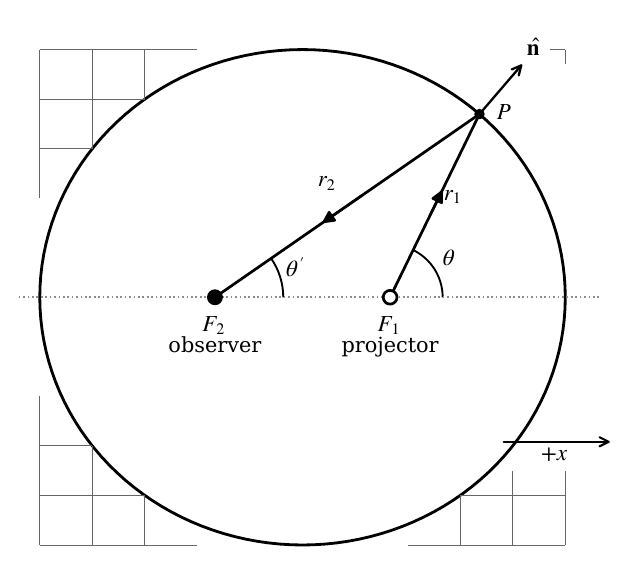}\caption{Meridian section for $e=1/3$ ($\beta=0.6$). The foci $F_1$ (open circle) and $F_2$ (filled circle) mark the projector and observer, respectively. Ray arrows indicate photon propagation; $\theta$ and $\theta'$ are viewing angles from $+x$. The outward unit normal $\hat{\mathbf n}$ lies on the line bisecting $\angle F_1PF_2$.}\label{fig:geo}\end{figure}

\begin{figure}[!htbp]\centering\includegraphics[width=.78\linewidth]{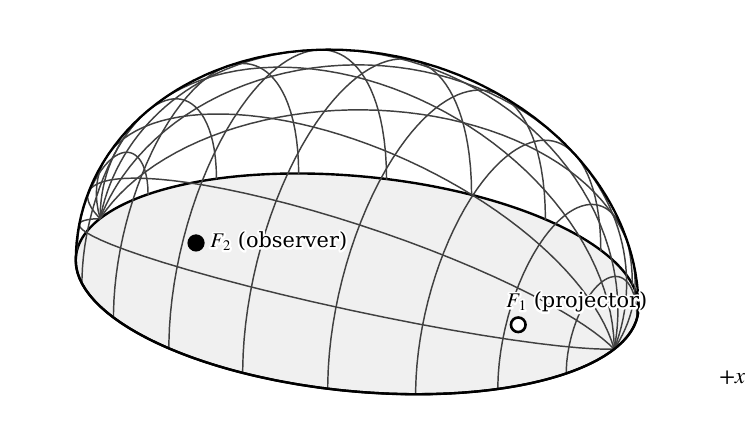}\caption{Proposed spheroidal dome for $\beta=0.9$. The open and filled circles represent the projector and the observer, respectively, located at the foci of the spheroid.}\label{fig:dome}\end{figure}

Each ray from either focus meets the surface exactly once, because the surface bounds a strictly convex body containing both foci. The focal correspondence is therefore a bijection of the sphere of directions onto itself. Figure~\ref{fig:geo} shows the ideal geometry; Figure~\ref{fig:dome} illustrates the upper half of the spheroid as a planetarium dome.

\noindent\textbf{Theorem.} The focal correspondence in Eq.~(\ref{eq:dir}) equals $\mathcal A_\beta$ with

\begin{equation}\label{eq:beta}\boxed{\beta=\frac{2e}{1+e^2}},\qquad \gamma=\frac{1+e^2}{1-e^2},\qquad e=\frac{\beta}{1+\sqrt{1-\beta^2}}.\end{equation}

\subsection{First proof: focal distances}

We first express the focal distances in terms of the input direction $\uu$, then use them to find the output direction $\uu'$. The sum of distances to the two foci is $2a$. Also, subtracting the two vectors in Eq.~(\ref{eq:dir}) gives $r_2\uu'-r_1\uu=F_1-F_2$. Thus

\begin{equation}\label{eq:triangle}r_1+r_2=2a,\qquad r_2\uu'=r_1\uu+2ae\ex.\end{equation}

Since both viewing vectors have unit length and $\uu\cdot\ex=\mu$, taking the squared norm of the vector equation gives
\[
r_2^2=r_1^2+4aer_1\mu+4a^2e^2.
\]
Using $r_2=2a-r_1$ and cancelling $r_1^2$ gives $r_1(1+e\mu)=a(1-e^2)$. Solving for $r_1$ and then for $r_2$, we obtain

\begin{equation}\label{eq:radii}r_1=\frac{a(1-e^2)}{1+e\mu},\qquad r_2=\frac{a(1+e^2+2e\mu)}{1+e\mu}.\end{equation}

The longitudinal and transverse components of Eq.~(\ref{eq:triangle}) are
\[
r_2\mu'=r_1\mu+2ae,\qquad r_2\uu'_\perp=r_1\uu_\perp.
\]
Dividing by $r_2$ and substituting the distances in Eq.~(\ref{eq:radii}) gives

\begin{equation}\label{eq:geommap}\mu'=\frac{(1+e^2)\mu+2e}{1+e^2+2e\mu},\qquad \uu'_\perp=\frac{1-e^2}{1+e^2+2e\mu}\uu_\perp.\end{equation}

To compare Eq.~(\ref{eq:geommap}) with the relativistic formula (\ref{eq:ab}), divide the numerator and denominator of each coefficient by $1+e^2$. Setting $\beta=2e/(1+e^2)$ gives
\[
1-\beta^2=\frac{(1-e^2)^2}{(1+e^2)^2},\qquad
\gamma=\frac{1+e^2}{1-e^2}.
\]
The transverse coefficient therefore becomes $1/[\gamma(1+\beta\mu)]=1/D$, and the longitudinal component becomes $(\mu+\beta)/(1+\beta\mu)$. Solving for $e$ gives $e=\gamma\beta/(\gamma+1)=\beta/(1+\sqrt{1-\beta^2})$. This is precisely Eq.~(\ref{eq:beta}), proving the theorem for the whole sphere. Reversing the foci implements the inverse map. At $e=0$ the two foci coincide and the map is the identity; $e=1$ would be a degenerate screen, not a realization of a light-speed observer.

\subsection{Second proof: two half-rapidity boosts}

Write the unit vector on the original sphere as $\mathbf m=(m_x,\mathbf m_\perp)$, where $\mathbf m_\perp=(m_y,m_z)$ and $m_x^2+|\mathbf m_\perp|^2=1$. Parameterize the stretched surface by $P=(a m_x,b\mathbf m_\perp)$. The vectors from the foci to $P$ are $(a(m_x-e),b\mathbf m_\perp)$ and $(a(m_x+e),b\mathbf m_\perp)$, respectively. Using $b^2=a^2(1-e^2)$ and $|\mathbf m_\perp|^2=1-m_x^2$, their squared lengths are
\[
\begin{aligned}
r_1^2&=a^2(m_x-e)^2+b^2(1-m_x^2)=a^2(1-e m_x)^2,\\
r_2^2&=a^2(m_x+e)^2+b^2(1-m_x^2)=a^2(1+e m_x)^2.
\end{aligned}
\]
Both factors $1\pm e m_x$ are positive. Dividing the focal vectors by $r_1=a(1-e m_x)$ and $r_2=a(1+e m_x)$ as in Eq.~(\ref{eq:dir}), we obtain

\begin{equation}\label{eq:stretch}\mu=\frac{m_x-e}{1-e m_x},\quad \mu'=\frac{m_x+e}{1+e m_x},\qquad \uu_{\perp}=\frac{\sqrt{1-e^2}\mathbf m_\perp}{1-e m_x},\quad \uu'_{\perp}=\frac{\sqrt{1-e^2}\mathbf m_\perp}{1+e m_x}.\end{equation}

Allowing signed speed ratios along $x$, comparison with Eq.~(\ref{eq:ab}) gives $\uu=\mathcal A_{-e}(\mathbf m)$ and $\uu'=\mathcal A_e(\mathbf m)$. A boost with speed ratio $e$ is the inverse of one with $-e$, so $\mathbf m=\mathcal A_e(\uu)$. Consequently,
\[
\uu'=\mathcal A_e\bigl(\mathcal A_e(\uu)\bigr)
=\mathcal A_{2e/(1+e^2)}(\uu).
\]
The last equality uses the collinear velocity-addition law. This proves the same calibration without solving for $r_1$ as a function of $\mu$.

This argument makes the relation to Hamilton's one-focus construction precise~\cite{hamilton}. A scene labeled on a sphere by $\mathbf m$ is stretched together with that sphere; the view from one focus corresponds to speed $e$. The direction of $P$ from the center of the already stretched spheroid is generally \emph{not} $\mathbf m$. Simply projecting an unmodified angular scene from the center of an already formed spheroid would therefore not realize this one-focus construction. In the two-focus arrangement, it is the correspondence of the two focal views that composes the boosts.

Writing $\eta=\operatorname{artanh}\beta$ for the rapidity, Eq.~(\ref{eq:beta}) and the double-angle identity for $\tanh$ give $\eta=2\operatorname{artanh}e$. To express the map in angular coordinates, use $\tan^2(\theta/2)=(1-\mu)/(1+\mu)$ and Eq.~(\ref{eq:ab}):
\[
\frac{1-\mu'}{1+\mu'}=\frac{1-\beta}{1+\beta}\frac{1-\mu}{1+\mu}.
\]
Since $\sqrt{(1-\beta)/(1+\beta)}=\exp(-\eta)=(1-e)/(1+e)$, taking the nonnegative square root yields the half-angle formula (with the rear pole understood by a limit):

\begin{equation}\label{eq:half}\tan\frac{\theta'}{2}=\frac{1-e}{1+e}\tan\frac{\theta}{2}=\exp(-\eta)\tan\frac{\theta}{2}.\end{equation}

To connect this with complex analysis, use the stereographic coordinate $w=\tan(\theta/2)\exp(\mathrm{i}\phi)$ on the celestial sphere, with $w=\infty$ at the rear pole. Equation~(\ref{eq:half}) then becomes $w'=\exp(-\eta)w$, a M\"obius transformation. The meridional half-angle relation agrees, with the appropriate angle convention, with the known two-focus map~\cite{plakhov,levi}. Rapidities add and the corresponding dilation factors multiply.

\subsection{A converse: uniqueness of the entire screen}

Fix two distinct points with $F_1-F_2=d\ex$, $d>0$. Suppose a full-sky screen is represented by a positive continuous radial function $r_1(\uu)$ about $F_1$ and is intersected exactly once by every ray from $F_2$. Assume the focal correspondence equals $\mathcal A_\beta$ for a prescribed $0<\beta<1$. Here the boost is directed from the observer $F_2$ to the projector $F_1$, along $F_1-F_2$. More generally, its fixed directions force the boost axis to be parallel to the focal line: at either fixed direction the two viewing vectors coincide, so their vector triangle requires $F_1-F_2$ to be parallel to that direction.

For nonaxial directions, the transverse component of $r_2\uu'=r_1\uu+d\ex$ is $r_2\uu'_\perp=r_1\uu_\perp$. Because $\uu'_\perp=\uu_\perp/D$ by Eq.~(\ref{eq:ab}) and $\uu_\perp\ne0$, we must have $r_2=Dr_1$. The longitudinal component then reads
\[
\begin{aligned}
d&=r_2\mu'-r_1\mu=r_1(D\mu'-\mu)\\
 &=r_1\bigl[\gamma\beta+(\gamma-1)\mu\bigr],
\end{aligned}
\]
where we used $D\mu'=\gamma(\mu+\beta)$ from Eqs.~(\ref{eq:D}) and (\ref{eq:ab}). Moreover, $r_1+r_2=(1+D)r_1$, and
\[
1+D=\frac{\gamma+1}{\gamma\beta}
\bigl[\gamma\beta+(\gamma-1)\mu\bigr],
\]
using $\gamma^2\beta^2=\gamma^2-1$. Hence the distance sum is independent of the input direction:

\begin{equation}\label{eq:inverse}r_1=\frac{d}{\gamma\beta+(\gamma-1)\mu},\qquad r_1+r_2=\frac{d(\gamma+1)}{\gamma\beta}.\end{equation}

The denominator is positive since $\gamma\beta>\gamma-1$. In the opposite boost direction, the signed speed ratio in these coordinates would be negative. Then $\gamma\beta+(\gamma-1)\mu<0$ for all $-1\leq\mu\leq1$, contradicting $d=r_1[\gamma\beta+(\gamma-1)\mu]>0$ for nonaxial directions. The assumed continuity of the radial function extends these relations to the two axial directions. Hence the screen is exactly the level surface of the sum of distances to $F_1,F_2$, with semimajor axis $a=d(\gamma+1)/(2\gamma\beta)$ and eccentricity $e=\gamma\beta/(\gamma+1)$. Its full-sky radial representation guarantees equality with the entire spheroid, rather than just a subset. The eccentricity agrees with Eq.~(\ref{eq:beta}). This is uniqueness within the stated class of screens, not uniqueness among arbitrary optical systems.

\clearpage
\section{Screen shape and angular calibration}

The calibration in Eq.~(\ref{eq:beta}) gives $1-e^2=2/(\gamma+1)$. Our two-focus design therefore has axis ratio

\begin{equation}\label{eq:axis}\frac{b}{a}=\sqrt{1-e^2}=\sqrt{\frac{2}{\gamma+1}}.\end{equation}

\begin{figure}[H]\centering\includegraphics[width=.98\linewidth]{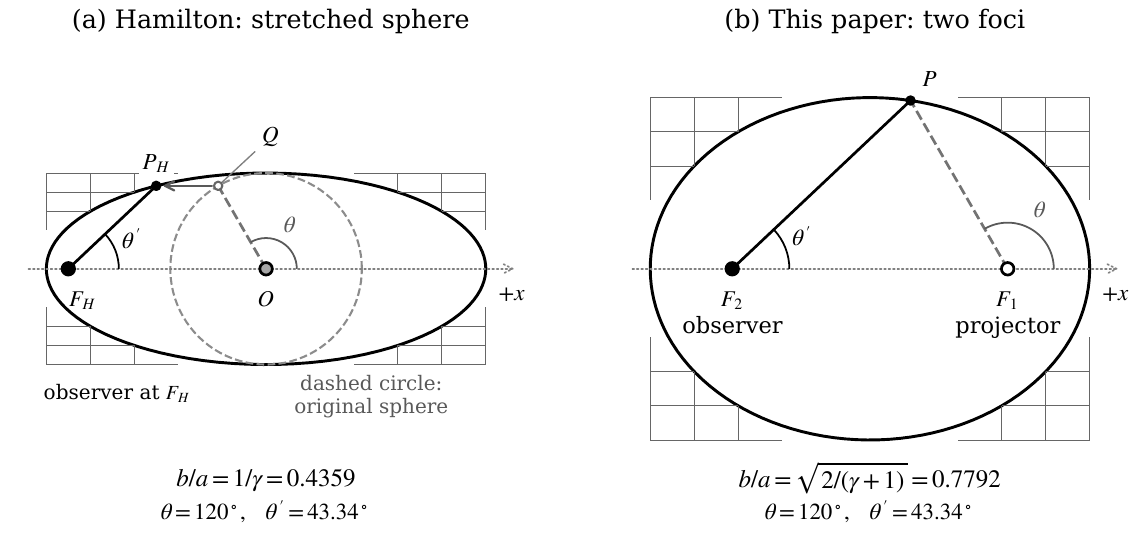}\caption{Comparison at $\beta=0.9$ and the same semimajor axis. (a) Hamilton's one-focus stretched-sphere construction: the dashed circle is the original sphere, $OQ$ denotes the input direction, and the horizontal arrow carries the label from $Q$ to $P_H$. The solid line from the observer at $F_H$ to $P_H$ is the output direction. The input is not the radial direction from $O$ to $P_H$. (b) Two-focus screen: the dashed line from the projector $F_1$ (open circle) to $P$ is the input direction; the solid line from the observer $F_2$ (filled circle) is the output direction. Both map $\theta=120^\circ$ to $\theta'\simeq43.34^\circ$. Corner grids mark tenths of the bounding rectangles.}\label{fig:comparison}\end{figure}

\begin{figure}[H]\centering\includegraphics[width=.83\linewidth]{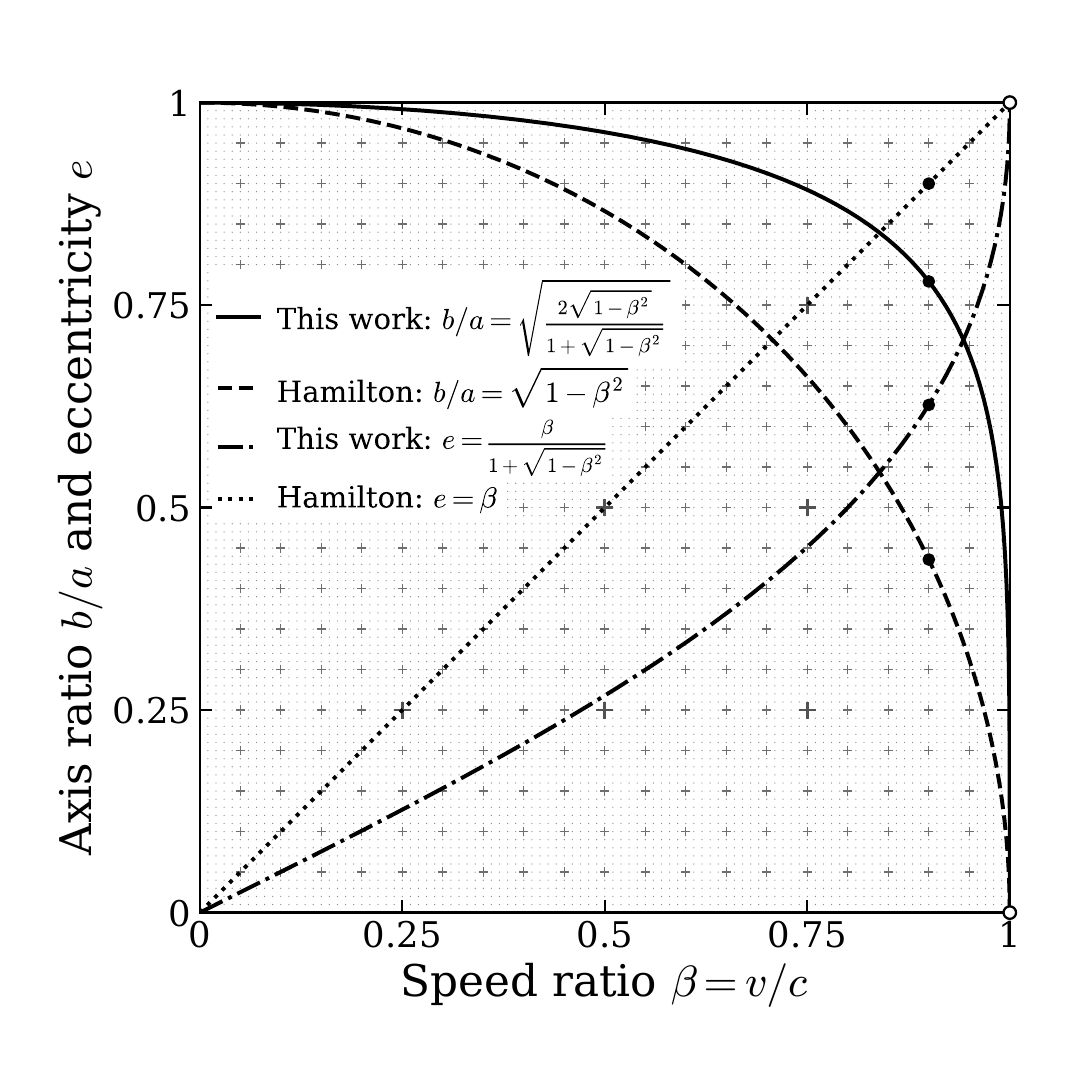}\caption{Axis ratios and eccentricities for our two-focus screen and Hamilton's one-focus construction. Filled circles mark $\beta=0.9$; open circles denote the degenerate limit.}\label{fig:shape}\end{figure}

\begin{figure}[H]\centering\includegraphics[width=.98\linewidth]{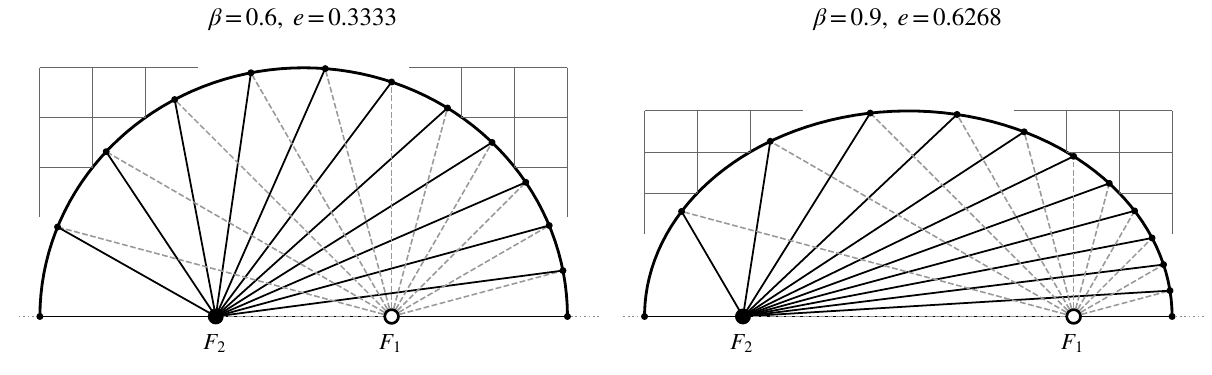}\caption{Upper meridian sections for $\beta=0.6$ and $0.9$. Dashed gray rays from $F_1$ at $15^\circ$ intervals and black sightlines from $F_2$ meet on the ellipses. Open and filled circles mark the projectors ($F_1$) and observers ($F_2$), respectively. Corner grids mark tenths of the bounding rectangles.}\label{fig:rays}\end{figure}

\begin{figure}[H]\centering\includegraphics[width=.83\linewidth]{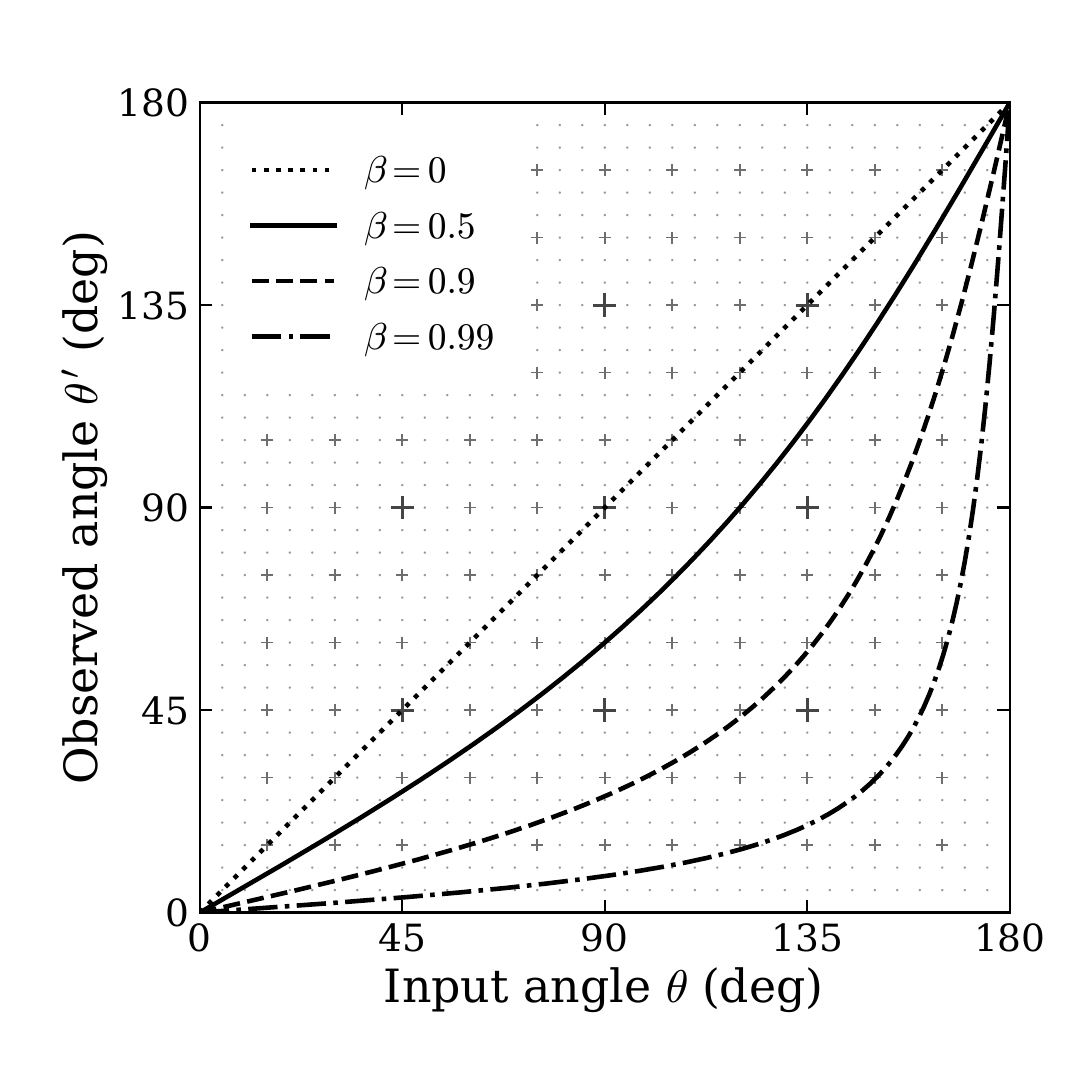}\caption{Input and output polar angles by (\ref{eq:ab}) for several speeds. Axial directions ($0^\circ$ and $180^\circ$) are fixed.}\label{fig:angles}\end{figure}

For a given simulated speed $\beta$, Hamilton's one-focus stretched-sphere construction instead has eccentricity $\beta$ and axis ratio $1/\gamma$. Figure~\ref{fig:comparison} shows the constructions at the same semimajor axis $a$ and the same input direction. In panel (a), a label at $Q=b\uu$ on the original sphere is carried to $P_H=(a\mu,b\uu_\perp)$ by stretching along $x$ by $\gamma$, with $b=a/\gamma$. The observer at the focus $F_H=-a\beta\ex$ sees this label in direction $\uu'$. In panel (b), the input direction is the actual ray from $F_1$, rather than a label on a sphere that must be stretched. Both constructions yield the same output angle. Figure~\ref{fig:shape} compares their axis ratios and eccentricities over the range of speed ratios. At $\beta=0.9$, the two-focus ratio is approximately $0.7792$, compared with $0.4359$ for the one-focus construction. Figures~\ref{fig:rays} and \ref{fig:angles} illustrate the angular crowding and the exact calibration.

\section{Focal distances, Doppler factor, and solid angle}

Dividing the distances in Eq.~(\ref{eq:radii}) and using the calibration (\ref{eq:beta}) gives
\[
\frac{r_2}{r_1}=\frac{1+e^2+2e\mu}{1-e^2}=\gamma(1+\beta\mu).
\]
By Eq.~(\ref{eq:D}), this is exactly the Doppler factor. Substitution of $r_2=Dr_1$ into the focal property $r_1+r_2=2a$ then gives both distances in terms of $D$:

\begin{equation}\label{eq:geomD}\boxed{D=\frac{r_2}{r_1}},\qquad r_1=\frac{2a}{1+D},\qquad r_2=\frac{2aD}{1+D}.\end{equation}

Thus the distance ratio gives the relativistic frequency ratio $\nu'/\nu$, although the projected light itself undergoes no frequency shift.

The directions with $D>1$ (blueshift in relativity) correspond to patches nearer the projector than the observer. The directions with $D<1$ have the opposite relation.

Let $\hat{\mathbf n}$ be the outward unit normal at $P$. To find the solid angle subtended by a screen patch, we need the angle between each viewing direction and this normal. The gradient with respect to $P$ of $r_i=|P-F_i|$ is $(P-F_i)/r_i$. Since the screen is the level surface $r_1+r_2=2a$, its outward unit normal is
\[
\hat{\mathbf n}=\frac{\uu+\uu'}{|\uu+\uu'|}.
\]
Taking dot products with $\uu$ and $\uu'$ gives the same positive cosine $q=\sqrt{(1+\uu\cdot\uu')/2}$. To evaluate it, use the squared norm of $r_2\uu'-r_1\uu=2ae\ex$ in Eq.~(\ref{eq:triangle}):
\[
4a^2e^2=r_1^2+r_2^2-2r_1r_2\uu\cdot\uu'.
\]
Since $r_1+r_2=2a$ and $a^2(1-e^2)=b^2$, it follows that
\[
1+\uu\cdot\uu'=\frac{(r_1+r_2)^2-4a^2e^2}{2r_1r_2}=\frac{2b^2}{r_1r_2}.
\]
Substituting into $q$ and using Eq.~(\ref{eq:geomD}) yields

\begin{equation}\label{eq:q}q=\hat{\mathbf n}\cdot\uu=\hat{\mathbf n}\cdot\uu'=\frac{b}{\sqrt{r_1r_2}}=\frac{b}{a}\frac{1+D}{2\sqrt D}.\end{equation}

An infinitesimal patch of physical area $\dd A$ has projected area $q\dd A$ perpendicular to either viewing direction. The corresponding solid angles are $\dd\Omega=q\dd A/r_1^2$ at $F_1$ and $\dd\Omega'=q\dd A/r_2^2$ at $F_2$. In their ratio the common projected area cancels. Using Eq.~(\ref{eq:geomD}), we obtain

\begin{equation}\label{eq:jac}\boxed{\frac{\dd\Omega'}{\dd\Omega}=\left(\frac{r_1}{r_2}\right)^2=D^{-2}.}\end{equation}

Equation (\ref{eq:jac}) also follows directly from aberration. In coordinates $(\mu,\phi)$, the positive solid-angle measure is $\dd\Omega=\dd\mu\,\dd\phi$. The azimuth is unchanged, and differentiating Eq.~(\ref{eq:ab}) at fixed $\beta$ gives
\[
\frac{\dd\mu'}{\dd\mu}=\frac{1-\beta^2}{(1+\beta\mu)^2}=D^{-2}.
\]
This is the Jacobian of the map in these coordinates. The map multiplies local angular number density by $D^2$ at corresponding directions. For example, uniformly distributed input directions have a fraction $(1+\beta)/2$ in the observed forward hemisphere, because $\mu'>0$ exactly when $\mu>-\beta$. At $\beta=0.9$ the fraction is $95\%$.

\section{Classroom implementation and scope}\label{sec:scope}

A tabletop demonstration requires paper, a ruler, a protractor and a string held by two pins. Choose $\beta=0.9$ and $a=20$ cm. The formulas give $e\simeq0.6268$, $b\simeq15.6$ cm and a focal separation of $25.1$ cm. Draw the ellipse, label the foci, mark intersections of rays leaving $F_1$ every $15^\circ$, and measure the corresponding angles from $F_2$. A ray at $90^\circ$ should be seen at $25.84^\circ$. Use the ruler to measure $r_1,r_2$ and compare their ratio with Eq.~(\ref{eq:geomD}). Table~\ref{tab:cal} gives additional design values.

\begin{table}[!htbp]\centering\caption{Calculated screen parameters. Last column: output angle for a transverse input ray.}\label{tab:cal}\par\vspace{8pt}\begin{tabular}{rrrr}\toprule $\beta$ & $e$ & $b/a$ & $\theta'(90^\circ)$\\\midrule
0 & 0.0000 & 1.0000 & $90.00^\circ$ \\
0.25 & 0.1270 & 0.9919 & $75.52^\circ$ \\
0.5 & 0.2679 & 0.9634 & $60.00^\circ$ \\
0.6 & 0.3333 & 0.9428 & $53.13^\circ$ \\
0.9 & 0.6268 & 0.7792 & $25.84^\circ$ \\
0.99 & 0.8676 & 0.4972 & $8.11^\circ$ \\
0.999 & 0.9562 & 0.2926 & $2.56^\circ$ \\\bottomrule\end{tabular}\end{table}

Suggested exercises are to derive the velocity-addition relation from the two half boosts, verify the forward-hemisphere fraction $(1+\beta)/2$, and recover the unique screen from Eq.~(\ref{eq:inverse}). In a three-dimensional demonstration, direction-coded markers can be placed on a partial spheroidal surface and photographed from $F_2$. An actual full-sky projector would require control of apertures, occlusions, scattering and focal alignment.

For illustration, write $D_+=\sqrt{(1+\beta)/(1-\beta)}$ and model the projector of radius $s$ at $F_1$ and an opaque head of radius $h$ at $F_2$ as spheres centered at the foci, with $s,h\ll d=2ae$. The projector blocks a forward cone of output angular radius $\arcsin(s/d)\simeq s/d$; its input radius is approximately $D_+s/d$ by Eq.~(\ref{eq:half}). The head blocks a rear cone of input radius $\arcsin(h/d)\simeq h/d$, expanded to approximately $D_+h/d$ in the output. These approximations require both input and output cones to be small. A transverse displacement $\delta$ of either focal aperture causes an angular error of order $\delta/r_i$ for the relevant focus. A partial screen or separately measured directions avoids the need for an unobstructed full-sky dome.

\subsection{Single-event images and the Penrose--Terrell effect}

The aberration formula~(\ref{eq:ab}) concerns photons arriving at the same spacetime event, irrespective of their sources' distances or velocities. The input must be the full angular image received at that event by an observer at rest in $S$, including the correct retarded emission events and occlusions. Each labeled direction in this reference image is mapped by Eq.~(\ref{eq:ab}) to the direction seen by the observer in $S'$. The arrangement thus reproduces the angular geometry of a single image even for nearby or moving sources. The direction map preserves the visibility and occlusion information in the reference image.

For example, consider a stationary opaque cube with faces parallel to the coordinate planes and a simulated observer traveling along $+x$. Suppose the observer travels in the horizontal plane through the cube's center, far enough to the side and past the $+x$ face to see two faces in $S$. Choose the event at which the direction to the cube's center satisfies $\cos\theta=-\beta$. Equation~(\ref{eq:ab}) gives $\theta'=90^\circ$; for $\beta=0.9$ this corresponds to $\theta\simeq154.16^\circ$ in $S$. The two visible faces of the reference image remain visible in $S'$, while the ray toward the geometric center is mapped to the transverse direction. Thus, besides the side facing the observer, the face with outward normal $\ex$ remains visible when the cube appears transverse. This illustrates the Penrose--Terrell effect through the transformation of the visible angular image~\cite{penrose,terrell}. A rigid rotation of the entire image is not an exact description for arbitrary angular extents.

The angular map is also conformal. From Eq.~(\ref{eq:ab}), $\sin\theta'=|\uu'_\perp|=D^{-1}\sin\theta$. Equation~(\ref{eq:jac}) and $\mu=\cos\theta$ give, away from the poles,
\[
\sin\theta'\,\dd\theta'=D^{-2}\sin\theta\,\dd\theta,
\qquad \dd\theta'=D^{-1}\dd\theta.
\]
Since $\dd\phi'=\dd\phi$, the two orthogonal angular length elements $\dd\theta$ and $\sin\theta\,\dd\phi$ both scale by $D^{-1}$. Thus at each point the local scale factor is independent of the tangent direction, which is the conformal property (extending to the poles by continuity). Since the map is M\"obius, circles on the celestial sphere are mapped to circles. This is consistent with the circular angular outline of a sphere in the Penrose--Terrell analysis~\cite{penrose,terrell}.

For a movie at a fixed boost, the same screen can be used with reference images updated at successive observation events using the corresponding past-light-cone data. The present geometrical results provide a basis for future radiometric extensions and experimental validation of the proposed apparatus.
\section{Conclusion}
The two-focus geometry realizes the full aberration map without angular prewarping, and the focal distances encode the Doppler factor and Jacobian. The converse determines the unique shape under the stated radial hypotheses. The two proofs and the stretched-sphere comparison connect Euclidean geometry with relativistic velocity addition. With the correct reference image it also reproduces the angular geometry of single-event Penrose--Terrell images, without a distant-source assumption. Rendering the corresponding color and radiance changes requires separate control of the projected light. This is an exact angular model, with the Doppler factor given by the ray-length ratio $r_2/r_1$.

\clearpage
\appendix
\section{Terminology and conventions}\label{app:glossary}
The following definitions specify the mathematical terminology and conventions relevant to the construction.

{\footnotesize\setlength{\tabcolsep}{4pt}\renewcommand{\arraystretch}{1.01}
\begin{longtable}{@{}>{\raggedright\arraybackslash}p{.32\linewidth}>{\raggedright\arraybackslash}p{.65\linewidth}@{}}
\toprule Term & Meaning in this paper\\\midrule\endfirsthead
\toprule Term & Meaning in this paper\\\midrule\endhead\bottomrule\endfoot
\multicolumn{2}{@{}l}{\textit{Spheroids and geometry}}\\[2pt]
Ellipse; ellipsoid & Unit level set of a positive-definite quadratic form in centered coordinates (2D or 3D).\\
Prolate spheroid & Surface formed by rotating an ellipse about its major axis (including the spherical limit).\\
Eccentricity & $e=\sqrt{1-b^2/a^2}=|F_1-F_2|/(2a)$; ratio of focal separation to major-axis length, not the axis ratio.\\
Focus (plural: foci) & The points $F_1=ae\ex$ and $F_2=-ae\ex$; $r_1+r_2=2a$ on the surface.\\
Focal distance & $r_i=|P-F_i|$, not the focal length of a lens.\\
Focal separation & Distance $d=|F_1-F_2|=2ae$ between the foci.\\
Semimajor axis; transverse semiaxis & Half the axial diameter $a$; half the transverse diameter $b$.\\
Axis ratio & $b/a$, the transverse-to-major semiaxis ratio.\\
Meridian section & Section by a plane containing the major axis.\\
Orthographic projection & Projection along lines perpendicular to the image plane.\\
Strictly convex body & A convex body whose boundary contains no nontrivial line segment.\\
Outward unit normal & Unit vector perpendicular to the surface, directed outward.\\
Level surface & A surface on which a scalar function is constant.\\
Radial function & Distance from a specified interior point to the screen along each ray.\\
Full-sky radial screen & A positive continuous radial graph about $F_1$ meeting every ray from $F_2$ exactly once.\\
Degenerate screen & At fixed $a$, the limit $b\to0$ collapses the surface to a line segment.\\
\addlinespace[4pt]
\multicolumn{2}{@{}l}{\textit{Spherical geometry and complex analysis}}\\[2pt]
Celestial sphere; unit sphere & The celestial sphere is $S^2=\{\mathbf u:|\mathbf u|=1\}$, with directions toward sources.\\
Polar angle; azimuth & $\theta$ measured from $+x$; $\phi$ measured around the $x$ axis.\\
Direction cosine & Here $\mu=\cos\theta$, $\mu'=\cos\theta'$.\\
Solid angle & Area on the unit direction sphere, measured in steradians.\\
Solid-angle Jacobian & Local input-to-output solid-angle scale $\dd\Omega'/\dd\Omega=D^{-2}$.\\
Stereographic coordinate & $w=\tan(\theta/2)\exp(\mathrm{i}\phi)$, with the forward pole at $0$ and the rear pole at $\infty$.\\
M\"obius transformation; fractional-linear transformation & $w\mapsto(Aw+B)/(Cw+H)$, on the extended complex plane; complex coefficients with $AH-BC\ne0$.\\
Conformal map & A map preserving local angles, not necessarily lengths.\\
Dilation & Multiplication by a positive real scale; here $w'=\exp(-\eta)w$.\\
Fixed point & A point mapped to itself; here the two axial directions for $\beta>0$.\\
Bijective map & One-to-one and onto.\\
Half-angle formula & Here $\tan(\theta'/2)=\exp(-\eta)\tan(\theta/2)$.\\
Angular number density & Number of source labels per unit solid angle, not a radiometric quantity.\\
\end{longtable}}

\clearpage
\section{Notation and variables}
The prime denotes a transformed quantity or a viewing direction from $F_2$, as specified in the text. Angles in formulas are in radians; figures may use degrees. A unit of 1 denotes a dimensionless quantity; -- indicates an object or label rather than a scalar unit. The letter $e$ denotes eccentricity, whereas $\exp$ denotes the exponential function.
{\small\setlength{\tabcolsep}{4pt}\renewcommand{\arraystretch}{1.04}\begin{longtable}{@{}p{.26\linewidth}p{.46\linewidth}p{.22\linewidth}@{}}
\toprule Symbol & Meaning & Unit\\\midrule\endfirsthead\toprule Symbol & Meaning & Unit\\\midrule\endhead\bottomrule\endfoot
$S,S'$ & Reference and boosted inertial frames & --\\
$c,v$ & Speed of light in vacuum; simulated observer speed & $\mathrm{m\,s^{-1}}$\\
$\beta,\gamma,\eta$ & Speed ratio $v/c$; Lorentz factor; rapidity & 1\\
$x,y,z;\ \ex$ & Cartesian coordinates; positive axial unit vector & m; 1\\
$\mathcal E$ & Spheroidal screen surface & --\\
$a,b,e$ & Major and transverse semiaxes; eccentricity & m, m, 1\\
$b/a$ & Axis ratio & 1\\
$F_1,F_2,P$ & Projector focus; observer focus; screen point & --\\
$O,Q,P_H,F_H$ & Sphere center; original label position; stretched label position; Hamilton observer focus & --\\
$d,r_1,r_2$ & Focal separation; distances from each focus to $P$ & m\\
$\uu,\uu'$ & Unit source/viewing directions from the two foci & 1\\
$\uu_\perp,\uu'_\perp$ & Transverse components of viewing directions & 1\\
$\theta,\theta',\phi$ & Input and output polar angles; azimuth & rad\\
$\mu,\mu'$ & Cosines of polar angles & 1\\
$\mathbf m,m_x,\mathbf m_\perp$ & Unit vector before stretching; axial component; transverse vector $(m_y,m_z)$ & 1\\
$p^\alpha,p_x,\mathbf p_\perp; E,E'$ & Photon four-momentum ($\alpha=0,1,2,3$), axial and transverse momentum; photon energies & kg m/s; J\\
$\nu,\nu'$ & Input and transformed frequencies & Hz\\
$D,D_+$ & Doppler factor; its forward-pole value & 1\\
$\mathcal A_\beta$ & Aberration map on the direction sphere & --\\
$w,w'$ & Complex stereographic coordinates & 1\\
$\hat{\mathbf n},q$ & Outward unit normal; common positive direction cosine & 1\\
$\dd A;\ \dd\Omega,\dd\Omega'$ & Physical patch area; input/output solid-angle elements & $\mathrm{m^2}$; sr\\
$s,h,\delta$ & Projector radius; head radius; focal offset & m\\
\end{longtable}}

\clearpage
\section{Meaning of the numbered equations}\label{app:equations}
The following table summarizes the role of each numbered equation in the text.
{\small\setlength{\tabcolsep}{4pt}\renewcommand{\arraystretch}{1.18}
\begin{longtable}{@{}p{.09\linewidth}>{\raggedright\arraybackslash}p{.32\linewidth}>{\raggedright\arraybackslash}p{.55\linewidth}@{}}
\toprule Eq. & Subject & Meaning\\\midrule\endfirsthead
\toprule Eq. & Subject & Meaning\\\midrule\endhead\bottomrule\endfoot
(\ref{eq:D}) & Doppler factor $D$ & Frequency ratio $\nu'/\nu$ and photon-energy ratio $E'/E$ between the two inertial frames.\\
(\ref{eq:ab}) & Relativistic aberration $\mathcal A_\beta$ & Transformation of the axial component $\mu$ and transverse component $\uu_\perp$ into $\mu'$ and $\uu'_\perp$.\\
(\ref{eq:surface}) & Screen surface $\mathcal E$, eccentricity $e$ & Definition of the spheroidal surface and its eccentricity in terms of the semiaxes $a,b$.\\
(\ref{eq:dir}) & Focal directions $\uu,\uu'$ and distances $r_i$ & Distances from $F_i$ to $P$ and corresponding unit viewing vectors from the two foci ($i=1,2$).\\
(\ref{eq:beta}) & Speed calibration ($\beta,e,\gamma$) & Relations between eccentricity $e$, simulated speed ratio $\beta$ and Lorentz factor $\gamma$.\\
(\ref{eq:triangle}) & Focal geometry ($r_1,r_2$) & Constant distance sum $r_1+r_2=2a$ and the vector relation $r_2\uu'-r_1\uu=2ae\ex$.\\
(\ref{eq:radii}) & Focal distances $r_1,r_2$ & Explicit distances to $P$ in terms of $a,e$ and the input direction cosine $\mu$.\\
(\ref{eq:geommap}) & Geometric aberration $\uu\mapsto\uu'$ & Focal transformation of $\mu,\uu_\perp$ into $\mu',\uu'_\perp$; it matches (\ref{eq:ab}) under (\ref{eq:beta}).\\
(\ref{eq:stretch}) & Two half-rapidity boosts ($\mathbf m,e$) & Viewing directions $\uu,\uu'$ from both foci expressed through $m_x,\mathbf m_\perp$ and $e$.\\
(\ref{eq:half}) & Half-angle relation ($\theta,\theta'$) & The tangent of the half-angle scales by $(1-e)/(1+e)=\exp(-\eta)$.\\
(\ref{eq:inverse}) & Screen uniqueness ($d,\beta,r_1,r_2$) & For fixed focal separation $d$ and a boost from $F_2$ to $F_1$ with $\beta>0$, the constant sum $r_1+r_2$ forces the spheroidal shape within the stated class of radial screens.\\
(\ref{eq:axis}) & Axis ratio $b/a$ & Transverse-to-major semiaxis ratio. Substituting $\gamma=(1-\beta^2)^{-1/2}$ gives the form in Fig.~\ref{fig:shape}: $b/a=\sqrt{\frac{2\sqrt{1-\beta^2}}{1+\sqrt{1-\beta^2}}}$.\\
(\ref{eq:geomD}) & Geometric Doppler factor $D$ & Frequency ratio $\nu'/\nu=r_2/r_1$; the screen does not itself change frequencies.\\
(\ref{eq:q}) & Common direction cosine $q$ & The angles of $\hat{\mathbf n}$ with $\uu$ and $\uu'$ are equal; $q$ is their common cosine.\\
(\ref{eq:jac}) & Solid-angle Jacobian $\dd\Omega'/\dd\Omega$ & Ratio of output to input solid-angle elements, equal to $(r_1/r_2)^2=D^{-2}$.\\
\end{longtable}}

\end{document}